\documentclass{iopjournal}
\usepackage{amsmath}
\usepackage{bm}
\usepackage{lmodern}
\usepackage{placeins}

\graphicspath{{figure/}{figures/}}

\begin{document}

\articletype{Topical Review} 

\title{Neutrinos in Core-Collapse Supernovae: Physics, Signals, and Observability}

\author{Yudai Suwa$^{1,2}$\orcid{0000-0002-7443-2215}}

\affil{$^1$Department of Earth Science and Astronomy, The University of Tokyo, Tokyo 153-8902, Japan}

\affil{$^2$Center for Gravitational Physics and Quantum Information, Yukawa Institute for Theoretical Physics, Kyoto University, Kyoto
606-8502, Japan}

\email{suwa@yukawa.kyoto-u.ac.jp}


\begin{abstract}
Core-collapse supernovae emit most of the gravitational binding energy liberated during collapse as neutrinos, making the neutrino burst one of the most direct probes of the central engine of stellar collapse. This review summarizes the current understanding of supernova neutrino emission from collapse through protoneutron-star cooling, with emphasis on the physical ingredients that determine the source-frame luminosities, spectra, and temporal structure of the signal. We discuss how microphysical opacities, radiation transport, finite-temperature nuclear physics, multidimensional hydrodynamics, accretion, and remnant evolution shape the neutronization, accretion, and cooling phases. The dependence of these features on progenitor structure, the equation of state (EOS), simulation dimensionality, and compact-remnant properties is reviewed with an eye toward observable diagnostics. Flavor conversion is treated as an uncertainty in the mapping from source-frame emission to Earth-frame fluxes and detector event rates, and must be propagated through signal interpretation and inference. We also assess observability with terrestrial detectors, low-latency burst alerts, detector-level forward modeling, and the scientific reach of a future Galactic event. Late-time light curves receive particular attention because they connect protoneutron-star cooling to constraints on remnant mass, radius, total emitted neutrino energy, and dense-matter physics; with suitable external priors, they may also constrain the distance, provided that detector response and backgrounds are modeled consistently. High-statistics multi-detector data, together with improved three-dimensional simulations and explicit treatment of theory and detector systematics, could make supernova neutrinos a quantitative probe of stellar collapse, explosion physics, and neutron-star formation.
\end{abstract}

\section{Introduction}
\label{sec:introduction}
Core-collapse supernovae (CCSNe) provide one of the few astrophysical settings where macroscopic hydrodynamics, nuclear microphysics, neutrino radiation transport, and neutrino quantum kinetics are all simultaneously relevant. The collapse and rebound of a massive stellar core release an energy of order $10^{53}\,\mathrm{erg}$, and approximately $99\%$ of that energy is emitted as neutrinos over a timescale of roughly ten seconds. Unlike electromagnetic radiation, which emerges from the envelope and is shaped by ejecta opacity and circumstellar interaction, neutrinos escape from deep inside the core and carry direct information about the thermodynamic and compositional state of matter near and above nuclear density.

The modern CCSN problem is therefore inherently multi-scale. On microscopic scales, charged- and neutral-current weak interactions set opacity, heating, and cooling rates. On mesoscopic scales, turbulence and shock dynamics in the gain region determine whether the stalled shock is revived. On global scales, progenitor structure and accretion history modulate luminosity, spectral hardness, and temporal variability. Flavor conversion enters this review primarily through the mapping from source-frame emission to observable fluxes and detector event rates. Since SN~1987A, progress has been substantial in each of these components, and the field has transitioned from largely qualitative scenarios to quantitatively testable predictions \cite{1966ApJ...143..626C,1966CaJPh..44.2553A,1987PhRvL..58.1490H,1987PhRvL..58.1494B,1988PhLB..205..209A,2012ARNPS..62..407J,2021Natur.589...29B,2016NCimR..39....1M,2024PTEP.2024eB101S}.

The SN~1987A neutrino burst established several core physical points that remain foundational today. First, it provided direct empirical support for the picture that core collapse releases most of its gravitational binding energy in neutrinos, with a burst duration of order $10\,\mathrm{s}$ consistent with protoneutron-star cooling timescales. Second, the observed event energies and counts were broadly compatible with thermal neutrino emission at tens-of-MeV scale, supporting diffusion-based cooling pictures rather than prompt electromagnetic-energy release from the core. Third, the near-coincident detections across independent detectors validated neutrino astronomy as a probe of the central engine and provided early constraints on neutrino properties (e.g., strong limits on large delays from finite neutrino mass and on exotic energy-loss channels). Although statistics were limited, SN~1987A transformed CCSN neutrinos from a theoretical expectation into an empirical framework for quantitative modeling \cite{1987PhRvL..58.1490H,1987PhRvL..58.1494B,1988PhLB..205..209A,2016NCimR..39....1M}.

In parallel, detector capabilities have expanded dramatically. Water Cherenkov detectors, liquid argon time projection chambers, liquid scintillator experiments, and large-volume optical Cherenkov detectors probe complementary channels and flavors. A Galactic supernova would produce very high statistics across this network, enabling time-resolved reconstruction of the neutrino burst and model discrimination beyond what has previously been possible \cite{2007ApJ...669..519I,2022NIMPA102766248A,2021EPJC...81..423A,2018arXiv180504163H,2016JPhG...43c0401A,2026ChPhC..50d3001A,2011A&A...535A.109A,2021NJPh...23c1201A}.

This review focuses on how core-collapse source physics is translated into observable neutrino signals: collapse and emission phases, microphysics and transport, explosion dynamics, signal characteristics, detector response, and detector-level inference. Flavor conversion and non-neutrino messengers are discussed only insofar as they affect this mapping or provide timing and contextual constraints. The final section summarizes key uncertainties and near-term priorities.

\section{Core-Collapse Supernovae and the Overall Picture of Neutrino Emission}
\label{sec:ccsn-neutrino-emission}

\begin{figure}[t]
\centering
\includegraphics[width=0.88\linewidth]{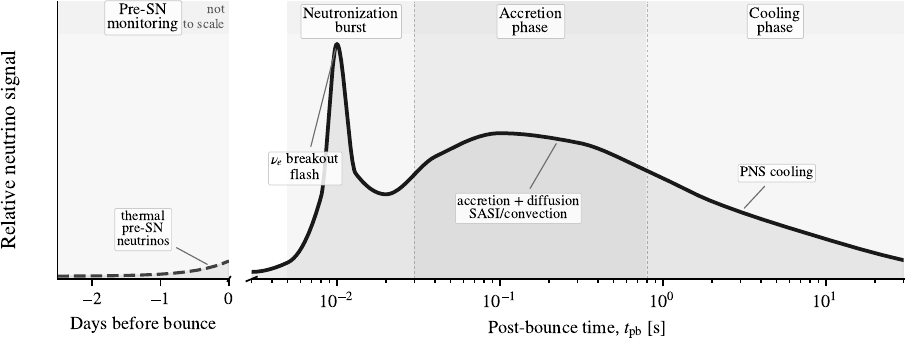}
\caption{Schematic timeline of the neutrino signal from a core-collapse supernova, showing pre-supernova emission, the neutronization burst, accretion phase, and cooling phase.}
\label{fig:signal-timeline}
\end{figure}
\subsection{Core collapse, bounce, and shock stall}
\label{sec:core-collapse-bounce}
The iron core of a massive star becomes unstable once electron degeneracy pressure can no longer offset gravity. Electron capture on heavy nuclei and free protons reduces the electron fraction and softens pressure support, while photodisintegration removes thermal support by consuming internal energy. Collapse accelerates until the inner core approaches nuclear density. At that point the equation of state (EOS) stiffens, halting the homologous inner-core infall and launching a pressure wave that steepens into an outward-propagating shock.

Prompt explosion generally fails in modern calculations \cite{1985ApJ...295...14B,2001PhRvD..63j3004L,2006A&A...447.1049B,2008ApJ...685.1069O}. The shock loses energy through the dissociation of infalling iron-group nuclei and neutrino emission from shocked material. Within tens of milliseconds after bounce, it stalls at a radius of order $100$--$200\,\mathrm{km}$ and becomes an accretion shock \cite{2012ARNPS..62..407J,2021Natur.589...29B}. This stalled-shock epoch is the central stage for neutrino-driven shock revival \cite{2006ApJ...652.1436F,2009ApJ...694..664M}.

The pre-shock accretion flow is strongly shaped by progenitor structure, especially the density gradient outside the iron core and the locations of shell interfaces. When composition interfaces with steep density drops reach the shock, transient reductions in ram pressure can improve conditions for shock expansion. Consequently, even before multi-dimensional effects are considered, progenitor-dependent accretion histories influence explosion susceptibility and neutrino luminosity evolution. Figure~\ref{fig:signal-timeline} summarizes the corresponding sequence of neutrino-emission phases.

\subsection{Protoneutron-star formation and post-bounce evolution}
\label{sec:pns-formation}
After bounce, the inner core becomes a hot, lepton-rich protoneutron star (PNS). During the first second post-bounce, the PNS continues to accrete through the stalled shock while neutrino diffusion removes energy and lepton number from its outer layers. The PNS contracts as thermal and lepton pressure decrease, and this contraction raises characteristic neutrino energies emitted from decoupling regions.

The post-bounce evolution is not spherically static \cite{2009ApJ...694..664M,2016PASA...33...48M}. Downflows from the shock penetrate toward the PNS surface and generate anisotropic accretion hot spots. In this context, the lepton-emission self-sustained asymmetry (LESA) reported in 3D models is an important named example of large-scale flavor-dependent emission anisotropy \cite{2014ApJ...792...96T}. At the same time, its quantitative amplitude, persistence, and detectability remain transport- and resolution-sensitive in current simulations, so LESA should be treated as a physically motivated but not yet fully settled ingredient in detector-level predictions. Meanwhile, negative lepton and entropy gradients can drive PNS convection, modifying diffusion pathways and neutrino emission geometry. These effects couple back to heating in the gain region through changes in luminosity and spectral shape \cite{2016PASA...33...48M,2021Natur.589...29B}.

In failed explosions, continued accretion can push the PNS above its maximum supported mass, leading to black-hole formation and an abrupt termination of neutrino emission. This sharp cutoff is a potentially powerful diagnostic of remnant formation channel and high-density EOS properties.

\subsection{Phases of supernova neutrino emission}
\label{sec:emission-phases}
A useful phenomenological decomposition of the neutrino burst consists of three phases. First is the neutronization burst, a short ($\sim 10$--$30\,\mathrm{ms}$) and intense $\nu_e$ flash produced by rapid electron capture near shock breakout from the neutrino trapping region. Second is the accretion phase (roughly $0.1$--$1\,\mathrm{s}$), during which both accretion power and diffusion contribute to luminosity. Third is the cooling phase (seconds to tens of seconds), when accretion weakens and PNS deleptonization and thermal diffusion dominate.

This decomposition is conceptually useful but not strictly separable in realistic models \cite{2010PhRvL.104y1101H,2014ApJ...792...96T,2013ApJS..205....2N,2008PhRvD..78h3014N,2019ApJ...881..139S,2021PTEP.2021a3E01S,2022ApJ...925...98N}. The transition between accretion and cooling can be gradual, and dimensional effects can produce persistent temporal modulation superposed on secular decline. Moreover, model classes with different explosion onset times, fallback histories, and remnant outcomes map these phases into distinct observable patterns. High-time-resolution observations will therefore be essential for physically meaningful phase identification.

\section{Neutrino Microphysics and Radiation Transport}
\label{sec:microphysics-transport}
\subsection{Neutrino production, absorption, and scattering}
\label{sec:neutrino-microphysics}
The dominant charged-current processes in supernova matter are
\begin{align}
 e^- + p &\rightarrow n + \nu_e, \\
 e^+ + n &\rightarrow p + \bar{\nu}_e,
\end{align}
with inverse reactions controlling absorption in optically thick and semitransparent regions. Neutral-current scattering on nucleons and nuclei redistributes neutrino angles and contributes to thermalization together with inelastic electron scattering. Pair processes, including $e^-e^+$ annihilation and nucleon--nucleon bremsstrahlung, are important especially for heavy-lepton neutrinos.

Accurate rates require more than free-gas weak cross sections. The importance of such corrections has been established across a broad opacity literature: recoil and weak-magnetism terms modify neutrino--antineutrino spectral differences; many-body and mean-field effects alter charged-current and neutral-current opacities in dense matter; and improved electron-capture rates on heavy nuclei change collapse deleptonization and the neutronization-burst initial conditions \cite{2006NuPhA.777..356B,2002PhRvD..65d3001H,2003PhRvL..91t1102H,2010NuPhA.848..454J,2012PhRvC..86f5803R,2017PhRvC..95d5807R,2016NCimR..39....1M,2024RvMP...96b5004V}. Although each correction may appear modest, cumulative effects can change gain-region heating and emitted spectra enough to alter explosion outcomes and inference from future observations.

In addition to charged-current emission and absorption, inelastic energy exchange with moving nucleons can modify the detailed spectral shape and hence the effective heating rate. A Kompaneets-type treatment for neutrinos provides one way to quantify how deviations from a thermal spectrum and bulk matter motion enter the heating problem \cite{2019PTEP.2019h3E04S}.

Electron-capture rates on heavy nuclei during collapse are another critical input, because they set the homologous core mass at bounce and the magnitude and shape of the neutronization burst. Improved nuclear rate tables have reduced systematic uncertainties, but sensitivities remain for nuclei far from stability and for high-density compositional transitions.

\subsection{Neutrino opacity, neutrinospheres, and decoupling}
\label{sec:neutrinospheres}
The term ``neutrinosphere'' is a useful shorthand but can be misleading if interpreted as a sharp surface. In realistic transport, decoupling is energy- and angle-dependent and occurs across a finite layer where different moments of the distribution function transition from diffusion to free streaming. Transport opacity and energy-exchange opacity define distinct effective depths.

Flavor-dependent interaction channels generate different decoupling hierarchies. Under typical post-bounce conditions, heavy-lepton species $\nu_x$ ($\nu_\mu$, $\nu_\tau$, and antiparticles) interact mainly via neutral currents and therefore decouple deeper in hotter matter than $\bar{\nu}_e$; electron neutrinos can maintain stronger coupling in neutron-rich matter because of charged-current absorption. Spectral ordering and decoupling hierarchies are therefore not fixed thermodynamic facts, but outcomes of the combined opacity set, density/temperature gradients, and transport treatment \cite{2003ApJ...590..971K,2006NuPhA.777..356B,2014ApJ...792...96T,2016NCimR..39....1M}.

\begin{figure}[t]
\centering
\includegraphics[width=0.9\textwidth]{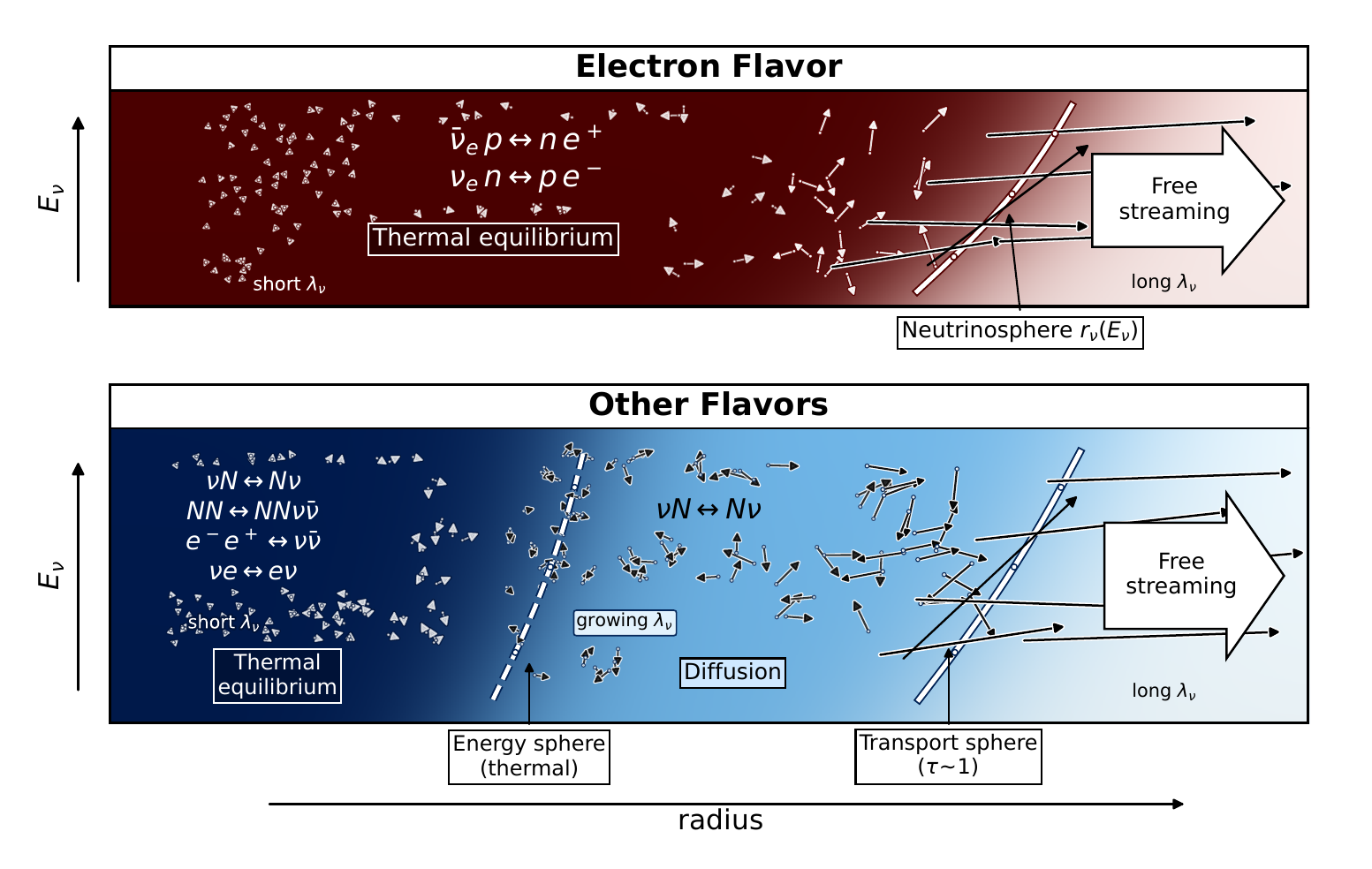}
\caption{Schematic picture of energy- and flavor-dependent neutrino decoupling in a core-collapse supernova, adapted and extended from Raffelt~\cite{2001ApJ...561..890R}. The horizontal direction represents radius, and the vertical direction in each panel represents neutrino energy \(E_\nu\). Short randomly oriented arrows indicate repeated scatterings with short mean free paths in the optically thick interior, while longer outward arrows at larger radii indicate the transition to free streaming as the neutrino mean free path \(\lambda_\nu\) increases. Electron-flavor neutrinos are shown with an effective charged-current neutrinosphere. For heavy-lepton flavors, thermal decoupling occurs at an energy sphere and transport decoupling at a farther-out transport sphere. The curved boundaries schematically show that higher-energy neutrinos generally decouple at larger radii; the actual layers depend on flavor, energy, interaction channel, matter profile, and transport treatment.}
\label{fig:neutrino-decoupling}
\end{figure}

Angular distributions near and above decoupling are especially important because they set net momentum exchange and heating in semitransparent regions. They also determine whether electron-lepton-number (ELN) crossings arise, making transport angular fidelity relevant to flavor-mapping uncertainties in the observable signal. An ELN angular crossing occurs when the difference between the energy-integrated angular number distributions of $\nu_e$ and $\bar{\nu}_e$ changes sign with propagation direction. Such crossings can lead to fast flavor instabilities driven by neutrino--neutrino interactions, potentially modifying the flavor-dependent spectra \cite{2021PhRvD.103l3025N,2024RvMP...96b5004V}. Figure~\ref{fig:neutrino-decoupling} illustrates this flavor- and energy-dependent decoupling structure.

\subsection{Approaches to neutrino transport in supernova simulations}
\label{sec:transport-methods}
Multi-group Boltzmann transport in full six-dimensional phase space is the most complete classical description, but it is computationally expensive, particularly in long-duration three-dimensional simulations. The difficulty of multidimensional CCSN modeling is ultimately rooted in this six-dimensional transport problem, coupled nonlinearly to hydrodynamics, gravity, nuclear physics, and weak interactions. This computational cost explains why practical simulations continue to balance transport fidelity against dimensionality, progenitor coverage, and run time \cite{2012PTEP.2012aA301K}. Different code families implement this compromise in different ways; Boltzmann or variable-Eddington-factor transport in lower dimensions, ray-by-ray or multidimensional spectral transport, two-moment M1 schemes in multidimensional general relativity (GR) or effective-GR simulations, and Monte Carlo or Boltzmann calculations as benchmarks for angular closure errors \cite{2001PhRvD..63j3004L,2006A&A...447.1049B,2008ApJ...685.1069O,2012ApJS..199...17S,2015ApJ...807L..31L,2020MNRAS.491.2715B,2021PhRvD.103l3025N}. Practical CCSN calculations therefore often rely on moment schemes, typically solving for energy and momentum moments with analytic closures (e.g., M1), while leakage-plus-heating approximations remain useful for exploratory parameter studies.

Moment methods capture many global features but can misrepresent crossing beams and detailed angular structure in semitransparent regions. These limitations matter when precise heating rates or ELN angular crossings are of interest. Ongoing work compares moment schemes with Monte Carlo transport and Boltzmann benchmarks to characterize where closures are robust and where they require correction.

A promising direction is hybrid transport: high-fidelity solvers in critical regions (e.g., near the neutrino decoupling and gain layers) combined with efficient closures elsewhere. This strategy aims to preserve computational tractability while improving predictive accuracy for observables that depend on subtle angular or spectral details.

\subsection{Compact equations for heating, transport, and detector response}
\label{sec:compact-equations}
A compact quantitative description helps connect simulation outputs to observables. In the gain region, the net specific heating rate can be represented schematically as
\begin{equation}
\dot{q}_{\mathrm{net}} \simeq \dot{q}_{\nu_e n}+\dot{q}_{\bar{\nu}_e p}-\dot{q}_{\mathrm{cool}},
\end{equation}
where $\dot{q}_{\mathrm{cool}}$ is the energy-loss rate per unit mass due to neutrino emission. The absorption terms $\dot{q}_{\nu_e n}$ and $\dot{q}_{\bar{\nu}_e p}$ describe heating by $\nu_e$ absorption on neutrons and $\bar{\nu}_e$ absorption on protons, respectively. Each of these terms, denoted generically by $\dot{q}_\nu$, is often approximated by
\begin{equation}
\dot{q}_{\nu} \propto \frac{L_{\nu}\langle E_{\nu}^2\rangle}{4\pi r^2}\,\kappa_{\mathrm{abs}}\,e^{-\tau_\nu},
\end{equation}
where $r$ is the radial distance from the stellar center, $L_\nu$ is luminosity, $\langle E_\nu^2\rangle$ is the second spectral moment, $\kappa_{\mathrm{abs}}$ is an absorption coefficient with the leading $E_\nu^2$ dependence factored out into $\langle E_\nu^2\rangle$, and $\tau_\nu$ is an effective optical depth \cite{1985ApJ...295...14B,2012ARNPS..62..407J,2006A&A...447.1049B,2009ApJ...694..664M}. The quantities $L_\nu$, $\langle E_\nu^2\rangle$, $\kappa_{\mathrm{abs}}$, and $\tau_\nu$ generally depend on $r$; this dependence is suppressed in the notation. In particular, the luminosity and spectral moment refer to the local neutrino radiation field in the gain region, rather than to quantities at Earth.

Shock revival is frequently diagnosed with a timescale ratio,
\begin{equation}
\frac{\tau_{\mathrm{adv}}}{\tau_{\mathrm{heat}}} \ge 1,
\end{equation}
where
\begin{equation}
\tau_{\mathrm{adv}} \sim \frac{M_{\mathrm{gain}}}{\dot{M}}, \qquad
\tau_{\mathrm{heat}} \sim \frac{|E_{\mathrm{bind,gain}}|}{\dot{Q}_{\mathrm{heat}}}.
\end{equation}
Here $M_{\mathrm{gain}}$ is the mass in the gain region, $\dot{M}$ is the mass-accretion rate, $E_{\mathrm{bind,gain}}$ is the binding energy of matter in the gain region, and $\dot{Q}_{\mathrm{heat}}$ is the integrated heating rate. Although this criterion is not sufficient in turbulent 3D flows, it remains a useful reduced diagnostic for model comparison \cite{2012ARNPS..62..407J,2021Natur.589...29B,2016PASA...33...48M}.

Neutrino radiation transport is governed by a Boltzmann equation,
\begin{equation}
\frac{Df_\nu}{Dt}=\mathcal{C}[f_\nu],
\end{equation}
for phase-space occupation $f_\nu(t,\mathbf{x},\mathbf{p})$ with collision integral $\mathcal{C}$. Suppressing normalization and energy weights, moment methods evolve angular moments for a fixed energy group that can be written schematically as
\begin{equation}
\mathcal{E}_\nu \propto \int f_\nu\,d\Omega_p, \qquad \mathbf{F}_\nu \propto \int \mathbf{n}\,f_\nu\,d\Omega_p,
\end{equation}
where $\mathcal{E}_\nu$ is the radiation-energy moment, $\mathbf{F}_\nu$ is the flux moment, $\mathbf{n}$ is the propagation-direction unit vector, and $d\Omega_p$ is the momentum-space solid angle. The hierarchy is closed via an approximate Eddington tensor. Closure choices directly affect semitransparent heating and ELN angular structure \cite{2001PhRvD..63j3004L,2006A&A...447.1049B,2021PhRvD.103l3025N}.

Flavor transformation modifies the source-frame flux before detector response is applied, so flavor-mapping uncertainties enter the same event-rate calculation. A commonly used detector event-rate expression for a single detection channel and a single incident neutrino flavor is
\begin{equation}
\frac{dN}{dt} = N_T\int dE_\nu\,\Phi_\nu(E_\nu,t)\,\sigma(E_\nu)\,\epsilon(E_\nu),
\end{equation}
where $N_T$ is the number of targets, $\Phi_\nu$ is the differential neutrino number flux at Earth after flavor conversion, $\sigma$ is the relevant cross section, and $\epsilon$ is efficiency. No sum over detection channels or neutrino flavors is implied. When several flavors contribute to a channel, their contributions are summed; the total event rate additionally sums over the relevant channels. This compact mapping underlies real-time alerting and offline Bayesian inference pipelines \cite{2012ARNPS..62...81S,2021EPJC...81..423A,2021NJPh...23c1201A}.

\section{Explosion Mechanism and Multi-Dimensional Hydrodynamics}
\label{sec:explosion-hydrodynamics}
\subsection{Delayed neutrino-heating mechanism}
\label{sec:delayed-neutrino-heating}
In the delayed neutrino-heating scenario, the stalled shock is revived when neutrino absorption behind the shock deposits enough energy to unbind matter and maintain outward shock motion. Absorption of $\nu_e$ on neutrons and $\bar{\nu}_e$ on protons dominates heating in the gain region. A useful qualitative criterion is that the heating timescale becomes shorter than the advection timescale through the gain layer.

However, no single scalar criterion is sufficient in realistic 3D flows. Explosion conditions depend on coupled evolution of accretion rate, PNS contraction, turbulence, and transport. Small shifts in neutrino luminosity, spectral hardness, or shock radius can move models across the threshold between runaway expansion and continued accretion. As a result, ``critical luminosity'' should be interpreted as a distribution conditioned on progenitor structure and model assumptions rather than a universal constant.

The mass-accretion history provides a useful bridge between progenitor structure and explodability: it controls both the accretion-powered neutrino luminosity and the ram pressure that the stalled shock must overcome. This connection appears in the critical-luminosity framework, in timescale-based explosion diagnostics, and in later progenitor-structure criteria based on compactness or two-parameter descriptions of the mass-infall history \cite{1993ApJ...416L..75B,2008ApJ...688.1159M,2011ApJ...730...70O,2016ApJ...818..124E,2016ApJ...816...43S,2016ApJ...821...38S}. The compactness parameter is $\xi_M=(M/M_\odot)/[R(M)/(1000\,\mathrm{km})]$, where $R(M)$ is the radius enclosing baryonic mass $M$ (often $2.5\,M_\odot$), evaluated at a specified evolutionary stage \cite{2011ApJ...730...70O}. In the two-parameter criterion of Ertl et al.~\cite{2016ApJ...818..124E}, $M_4$ is the enclosed mass in solar-mass units at an entropy of $4k_{\mathrm B}$ per baryon in the pre-collapse star, and $\mu_4$ is the radial mass gradient at that location in units of $M_\odot/(1000\,\mathrm{km})$. The quantities $\mu_4$ and $M_4\mu_4$ serve as proxies for the mass-accretion rate and the accretion-powered electron-flavor neutrino luminosity, respectively.

Modern 3D simulations from multiple code families broadly support delayed neutrino heating as the leading mechanism for ordinary, non-rapidly rotating CCSNe, while also revealing significant diversity in explosion timing, energetics, and remnant outcome \cite{2012ApJ...749...98T,2015ApJ...807L..31L,2015ApJ...808L..42M,2015MNRAS.448.2141M,2019MNRAS.489.2227V,2020MNRAS.491.2715B}. Early three-dimensional calculations with energy-dependent neutrino transport showed that non-axisymmetric flow can alter dwell times in the gain region, convective activity, and neutrino luminosities, while also highlighting the sensitivity of conclusions to numerical resolution and transport approximations \cite{2012ApJ...749...98T}. Systematic 2D/3D comparisons further show that shock revival, morphology, and explosion energetics can depend on dimensionality, seed perturbations, and resolution, so apparent trends from one simulation geometry should not be overinterpreted as universal \cite{2014ApJ...786...83T,2015ApJ...808L..42M,2015MNRAS.448.2141M}. At the same time, quantitative outcomes remain model dependent: explodability, onset time, and remnant mass depend sensitively on progenitor structure, transport treatment, resolution, and microphysics choices. In addition, special channels (e.g., rapidly rotating or strongly magnetized collapses) can require additional ingredients beyond the baseline delayed-heating picture; in rapidly rotating models, genuinely three-dimensional non-axisymmetric flows can modify energy transport from the PNS to the gain region and assist shock expansion \cite{2016MNRAS.461L.112T}. This diversity is physically meaningful and should be included in observational inference rather than treated as numerical noise.

\subsection{Gain region, heating and cooling balance}
\label{sec:gain-region}
The gain radius separates inner net-cooling layers from outer net-heating layers. Heating scales with local neutrino energy flux and charged-current absorption opacities, while cooling is sensitive to matter temperature and composition near the PNS surface. The net gain thus depends on both radiation field properties and hydrodynamic residence time.

Finite-temperature EOS choices enter through both bulk stiffness and composition: classic single-nucleus and relativistic-mean-field tables, as well as modern statistical models with distributions of nuclei and light clusters, can change PNS contraction, neutrino decoupling conditions, and the gain-region thermodynamics \cite{1991NuPhA.535..331L,1998PThPh.100.1013S,2010NuPhA.837..210H,2012ApJ...748...70H,2017RvMP...89a5007O}. EOS choices affect not only the late cooling signal but also the post-bounce explosion conditions through the PNS radius, accretion pattern, electron-antineutrino luminosity, and mass in the gain region \cite{2013ApJ...764...99S}. Finite-temperature EOS systematics, including the symmetry energy and the treatment of nuclear composition, influence PNS compactness, electron fraction, shock evolution, and neutrino emission, motivating treatment of EOS choice as a physical systematic in both simulations and detector-level inference \cite{2014EPJA...50...46F}.

Turbulence modifies this balance in several ways. Nonradial motions increase dwell times in the gain region, intermittent buoyant plumes carry heated matter outward, and turbulent pressure contributes to shock support. Conversely, coherent downflows can advect cold material inward and enhance cooling losses. Quantifying the competition between these effects requires time-resolved diagnostics rather than static snapshots.

Practical analyses often track quantities such as heating efficiency, advection-to-heating timescale ratios, and integrated net gain. These are useful but should be interpreted with caution because they can mask strong angular intermittency. For observable signal predictions, temporal variability generated in this region may be as informative as time-integrated energetics.

\subsection{Convection, SASI, and protoneutron-star convection}
\label{sec:convection-sasi}
Neutrino-driven convection in the gain region arises from negative entropy gradients and buoyancy amplification by heating. It typically promotes shock expansion and can reduce the critical conditions for explosion. The standing accretion shock instability (SASI), in contrast, is an advective-acoustic instability that drives large-scale sloshing and spiral motions of the shock.

Whether a model is convection-dominated or SASI-dominated depends on accretion conditions, shock radius, and progenitor structure \cite{2003ApJ...584..971B,2006ApJ...652.1436F,2009ApJ...694..664M,2010PASJ...62L..49S,2014ApJ...786...83T,2016MNRAS.461L.112T}. In some cases SASI and convection coexist and interact, generating complex, nonstationary flow patterns. High-time-resolution neutrino signals can carry imprints of this hydrodynamic variability: SASI-dominated models may produce quasi-periodic modulation, whereas convection-dominated models generate more stochastic variability; detectability depends on progenitor, viewing direction, detector statistics, and persistence of the instability \cite{2013PhRvL.111l1104T,2014ApJ...792...96T,2019MNRAS.489.2227V}. These same dynamics can also appear in gravitational-wave signals, providing contextual timing information for neutrino-signal inference.

Inside the PNS, convection induced by lepton and entropy gradients can increase neutrino luminosity at late times and alter the emergent flavor-dependent spectra. Accurate treatment of this region requires adequate numerical resolution, realistic microphysics, and transport methods that preserve the coupling between fluid mixing and neutrino diffusion.

\section{Characteristics of Supernova Neutrino Emission}
\label{sec:signal-characteristics}

\subsection{Pre-supernova neutrinos}

Before core collapse, massive stars emit pre-supernova (pre-SN) neutrinos during the final stages of nuclear burning and core contraction. Thermal processes, particularly electron--positron pair annihilation, produce neutrino--antineutrino pairs of all active flavors. Nuclear weak processes become increasingly important as collapse approaches: electron capture on nuclei produces $\nu_e$, while $\beta^-$ decay produces $\bar{\nu}_e$ \cite{2017ApJ...848...48K}. These emissions provide a potential precursor signal from nearby massive stars in the hours to days before collapse; their use for early warning is discussed in Section~\ref{sec:pre-sn-monitoring}.

\subsection{Neutronization burst}
\label{sec:neutronization-burst}
The neutronization burst is the earliest robust post-bounce feature of the CCSN neutrino signal. It is dominated by $\nu_e$ emission and occurs within tens of milliseconds after bounce, linked to shock breakout through layers where neutrinos transition from trapped to streaming. Because the underlying deleptonization process is relatively generic, the burst provides a useful fiducial marker for bounce timing and early-phase model alignment.

Liquid argon detectors are especially sensitive to this phase through charged-current $\nu_e$ absorption on argon nuclei, making them crucial for extracting burst shape and sensitivity to the flavor composition of the arriving flux \cite{2021EPJC...81..423A}. Combined analysis with water Cherenkov and scintillator data can further disentangle source evolution from flavor-mapping uncertainties. Even modest deviations from canonical burst morphology, if measured, could reveal nonstandard collapse conditions, unusual rotation profiles, or flavor-mapping effects in the immediate post-bounce observable signal.

\subsection{Accretion-phase emission}
\label{sec:accretion-phase}
During accretion, luminosities and mean energies reflect a combination of hot PNS diffusion and sustained infall through the stalled or marginally expanding shock. This phase is often the most time-variable. Multi-dimensional instabilities can induce fluctuations on millisecond to tens-of-milliseconds scales, and these fluctuations may be visible in high-statistics detectors \cite{2013PhRvL.111l1104T,2019MNRAS.489.2227V}.

Accretion-phase signals are particularly informative for explosion timing. A clear transition from high-luminosity accretion-powered emission to smoother cooling-dominated emission can constrain shock revival epoch and remnant growth history. In some models, modulation amplitude itself evolves with time as the balance between SASI activity and buoyancy-driven convection shifts.

After shock revival, the transition from accretion-dominated emission to a neutrino-driven wind connects the observable neutrino signal to post-explosion outflow conditions and nucleosynthesis diagnostics, although the latter is beyond the scope of this review \cite{2021ApJ...908....6S}. Because this phase is sensitive to both progenitor structure and transport details, robust interpretation will require model ensembles with quantified systematics, not single-template fitting.

\subsection{Cooling-phase emission}
\label{sec:cooling-phase}
In the cooling phase, net accretion onto the PNS decreases and deleptonization/thermal diffusion dominate the neutrino output. Luminosities gradually decline over seconds to tens of seconds, and flavor spectra tend to become less separated than in earlier stages, though differences persist and remain model dependent.

This epoch carries much of the integrated neutrino energy and is therefore central for constraining PNS binding energy release and EOS-dependent contraction histories \cite{1999ApJ...513..780P,2010PhRvL.104y1101H,2012PhRvL.108f1103R,2013ApJS..205....2N,2020PhRvC.101b5804F,2019ApJ...881..139S,2022ApJ...925...98N,2021PTEP.2021a3E01S,2016NCimR..39....1M}. It is also relevant to neutrino-mass limits from energy-dependent time-of-flight analyses, where long-duration statistics are advantageous.

PNS cooling has long been used as a probe of the remnant's thermal, lepton-number, and EOS evolution. Cooling calculations show that the late-time luminosity and mean energy depend on the PNS mass and radius, finite-temperature EOS, convection, and the adopted opacity set, providing the physical basis for treating the late tail as a source of remnant information rather than only as the declining end of the burst \cite{1999ApJ...513..780P,2010PhRvL.104y1101H,2012PhRvL.108f1103R,2013ApJS..205....2N,2020PhRvC.101b5804F}. Long-time simulations that connect collapse, explosion, and subsequent PNS cooling further motivate treating the cooling tail as part of neutron-star formation, and raise the possibility that changes in the PNS interior and crust formation may leave signatures in the late-time neutrino luminosity \cite{2014PASJ...66L...1S}.

\begin{figure}[tbp]
\centering
\includegraphics[width=0.6\linewidth]{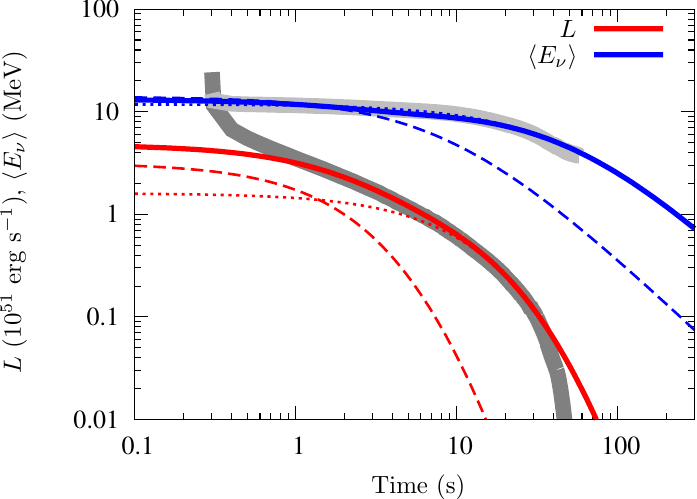}
\caption{Analytic protoneutron-star cooling light curves compared with a numerical cooling calculation. 
The figure illustrates how late-time luminosities and mean energies can be represented by compact templates with explicit dependence on remnant properties such as mass, radius, total emitted energy, surface density, and opacity. 
Adapted from \cite{2021PTEP.2021a3E01S}.}
\label{fig:pns-cooling-template}
\end{figure}

Within this broader context, Super-Kamiokande (SK)-oriented late-time light-curve studies provide concrete implementations of late-time cooling inference. Depending on the remnant mass and cooling model, Galactic supernova neutrinos can remain observable for tens of seconds or longer; in particular, neutrinos may remain detectable in SK beyond $30\,\mathrm{s}$ for some low-mass neutron-star models and beyond $100\,\mathrm{s}$ for some high-mass models at $10\,\mathrm{kpc}$. Event distributions measured in reverse time from the last observed event provide a compact diagnostic of the cooling tail and its dependence on PNS mass, while analytic diffusion-based light-curve solutions connect the luminosity and mean energy to PNS mass, radius, total emitted energy, surface density, and opacity \cite{2019ApJ...881..139S,2021PTEP.2021a3E01S}. Figure~\ref{fig:pns-cooling-template} illustrates this template strategy: the late-time cooling signal is reduced to a small set of physically interpretable remnant parameters while retaining the luminosity and mean-energy evolution needed for detector inference.

EOS-dependent studies of these late-time signals show that both high-density and low-density nuclear physics enter the detector rate: the former mainly through the PNS radius and the latter through the surface temperature. Thus, late-time spectroscopy and timing can complement early accretion-phase diagnostics in constraining dense-matter properties \cite{2022ApJ...925...98N}. Late-time departures from smooth cooling, if observed, could indicate fallback accretion, phase transitions, or approach to black-hole formation. Hence, continuous detector operation with stable low-background performance over long windows remains essential.

\subsection{Dependence on progenitor, equation of state, and dimensionality}
\label{sec:progenitor-eos-dimensionality}
Neutrino signals vary significantly with progenitor properties such as core compactness, shell interface placement, metallicity, and angular-momentum profile \cite{2011ApJ...730...70O,2012ApJ...757...69U,2013ApJS..205....2N,2016ApJ...818..124E,2016ApJ...821...38S,2016ApJ...816...43S,2020MNRAS.491.2715B}. Progenitor dependence is not well described by a monotonic function of zero-age main-sequence mass: compactness, shell-interface locations, and two-parameter measures of the accretion history (e.g., those based on $M_4$ and $\mu_4$; see Section~\ref{sec:delayed-neutrino-heating}) can organize explodability more effectively, but even these diagnostics must be calibrated against multidimensional simulations and microphysical assumptions. These inputs shape accretion histories and therefore modulate luminosity trajectories and spectral evolution during the first second post-bounce.

EOS stiffness affects PNS radius and temperature evolution, altering neutrino decoupling conditions and mean energies. Softer EOS models tend to produce more compact, hotter PNS configurations at comparable times, though the observable consequence depends on coupled transport and hydrodynamics.

Dimensionality introduces another systematic axis. Two-dimensional models can overemphasize large-scale coherent structures due to inverse cascade behavior, while three-dimensional turbulence redistributes power differently and can shift explosion thresholds and variability patterns. Future inference pipelines should treat dimensionality and transport approximations as explicit nuisance parameters.

Gravity treatment is another comparably important modeling axis: Newtonian, effective/pseudo-GR, and full-GR simulations can yield systematically different PNS compactness, accretion dynamics, neutrino luminosities, and spectral hardness at fixed progenitor and microphysics. Accordingly, gravity treatment should be treated alongside progenitor, EOS, and dimensionality in uncertainty-aware signal interpretation.

From the source-physics side, an important near-term goal is to map specific light-curve and spectral features to well-defined internal dynamics with quantified uncertainty. In practice, the most robust observables are likely combinations of timescales (e.g., rise, transition, and cooling slopes) and integrated energetics, rather than single sharp signatures. Developing this mapping across progenitor ensembles and transport choices is essential if detector-level precision is to translate into constraints on heating conditions, PNS contraction history, and remnant fate.

\section{Flavor conversion in the source-to-observer mapping}
\label{sec:flavor-conversion}

Flavor conversion is essential for connecting source-frame neutrino emission to fluxes at Earth, but detailed oscillation physics is not the focus of this review. Matter-enhanced conversion in the stellar envelope provides the baseline flavor mapping and depends on the density structure, shock evolution, mixing parameters, and mass ordering \cite{1978PhRvD..17.2369W,1985YaFiz..42.1441M,2000PhRvD..62c3007D,2003JCAP...06..009L,2020JHEP...09..178E,2024JHEP...12..216E}. For detector studies, this baseline mapping is usually folded into the calculation that turns emitted luminosities and spectra into event rates.

Collective and fast flavor conversion may further alter the arriving flavor composition, especially if neutrino angular distributions near decoupling produce conditions favorable to self-induced instabilities \cite{2010ARNPS..60..569D,2019PhRvD..99l3014R,2024RvMP...96b5004V}. Their nonlinear saturation, possible feedback on the source, and net detector-level imprint remain uncertain. In practice, therefore, flavor conversion should be included either through a controlled set of prescriptions or marginalized as a systematic uncertainty alongside source-model, cross-section, and detector-response uncertainties. In summary, Mikheyev--Smirnov--Wolfenstein (MSW) matter conversion provides the baseline mapping from source emission to fluxes at Earth, while collective and fast flavor conversion remain systematic uncertainties that should be propagated in signal interpretation.

\section{Neutrino Detection and Inference}
\label{sec:detection-inference}

\subsection{Stage 0: pre-supernova monitoring}
\label{sec:pre-sn-monitoring}
The discussion above has focused on burst-time inference, but practical neutrino readiness starts earlier. A pre-supernova (pre-SN) monitoring stage can provide hours-to-days precursor information from nearby massive stars, improve burst-era analysis readiness, and reduce false-alert ambiguity by combining detector and source-catalog information.

Current detector programs now span both dedicated pre-SN alerting and burst-era pipelines. In particular, the combined KamLAND--Super-Kamiokande pre-SN alert system demonstrates joint low-latency operations, while the Jiangmen Underground Neutrino Observatory (JUNO) has developed unified real-time monitoring for both pre-SN and SN neutrinos \cite{2024ApJ...973..140A,2024JCAP...01..057A}. At the source-population level, nearby red-supergiant (RSG) watchlists provide a practical prior for monitoring strategy. A recent Galactic catalog identifies 578 highly probable and 62 likely pre-SN candidates, which can be used to prioritize continuous monitoring and burst-time interpretation \cite{2024MNRAS.529.3630H}.

Operationally, Stage 0 should be treated as a probabilistic readiness phase rather than a deterministic collapse trigger. It can narrow the time window for burst searches, prioritize nearby candidates, and prepare burst-era likelihood analyses and detector cross-checks. It cannot, however, determine the exact collapse time, remnant outcome, or detailed explosion dynamics before the burst phase.

\subsection{Detection prospects in terrestrial neutrino observatories}
\label{sec:detector-prospects}

A future Galactic CCSN would be observed by a network of detectors with complementary flavor and channel sensitivity \cite{1998ApJ...496..216T,2012ARNPS..62...81S,2021NJPh...23c1201A,2024PTEP.2024eB101S}. Water Cherenkov detectors provide very high-statistics inverse beta decay (IBD) samples and directional constraints via elastic scattering; liquid argon detectors such as the Deep Underground Neutrino Experiment (DUNE) are particularly sensitive to $\nu_e$; liquid scintillator detectors offer excellent energy resolution and low thresholds; and high-volume optical Cherenkov detectors provide exquisite time-profile measurements \cite{2007ApJ...669..519I,2022NIMPA102766248A,2021EPJC...81..423A,2018arXiv180504163H,2016JPhG...43c0401A,2026ChPhC..50d3001A,2011A&A...535A.109A}. 

This complementarity is the key to breaking degeneracies \cite{2012ARNPS..62...81S,2018PhRvD..98f3013C,2000PhRvD..62c3007D,2003JCAP...06..009L}. For example, combining $\bar{\nu}_e$-dominated inverse beta data with $\nu_e$-sensitive argon data helps separate source spectral evolution from uncertainties in the flavor mapping to Earth. Time-resolved cross-detector analyses can also test for SASI-like modulation and constrain the onset of shock revival.

Beyond individual facilities, coordinated early-warning frameworks improve scientific return by enabling rapid cross-detector consistency checks and contextual follow-up when useful \cite{2021NJPh...23c1201A}. As detector sizes increase and analysis pipelines mature, the field is moving toward a more quantitative era for Galactic supernova neutrinos. For intermediate-distance events with only a small number of detected neutrinos, external timing information from optical transient surveys can reduce the search window and improve the statistical interpretation of sparse neutrino candidates, without requiring a broader electromagnetic follow-up program in the neutrino analysis itself \cite{2023PhRvD.107l3034H}.

\subsection{Initial alert packet and early localization}
\label{sec:burst-alerts}
From an observer-operations standpoint, a key practical question is what can be distributed in the first alert packet. In practice, the first alert product should prioritize reliability and machine-readability over maximal detail: a stable estimate of the burst reference time $T_0$, participating detectors, false-alarm information, and coarse localization when available. More detailed reconstruction products can be updated later as detector cross-checks, channel classification, and localization improve \cite{2025PhRvD.111i2006A,2024JInst..19P0017K,2021NJPh...23c1201A}.

\subsection{Detector-level forward modeling and joint inference}
\label{sec:forward-modeling}
\subsubsection{From simulation outputs to detector-level observables}
\label{sec:simulation-to-observables}
A key practical challenge is to map source-frame simulation outputs to detector-level event predictions in a statistically consistent way. Modern supernova simulations provide time-, energy-, angle-, and sometimes direction-dependent neutrino radiation fields at extraction radii. Detector analyses, in contrast, operate in terms of reconstructed observables: hit rates, reconstructed energies, delayed-coincidence tags, direction proxies, and trigger-level timing streams. The forward model connecting these spaces includes flavor conversion, propagation effects, interaction cross sections, detector response matrices, threshold and dead-time behavior, and background modeling. Precision analysis must propagate correlated uncertainties: source spectral shape, flavor-mapping prescription, cross sections, and detector calibration. In practice, this is handled with hierarchical inference in which astrophysical and detector nuisance parameters are fit simultaneously.

\begin{figure}[tbp]
\centering
\includegraphics[width=0.82\linewidth]{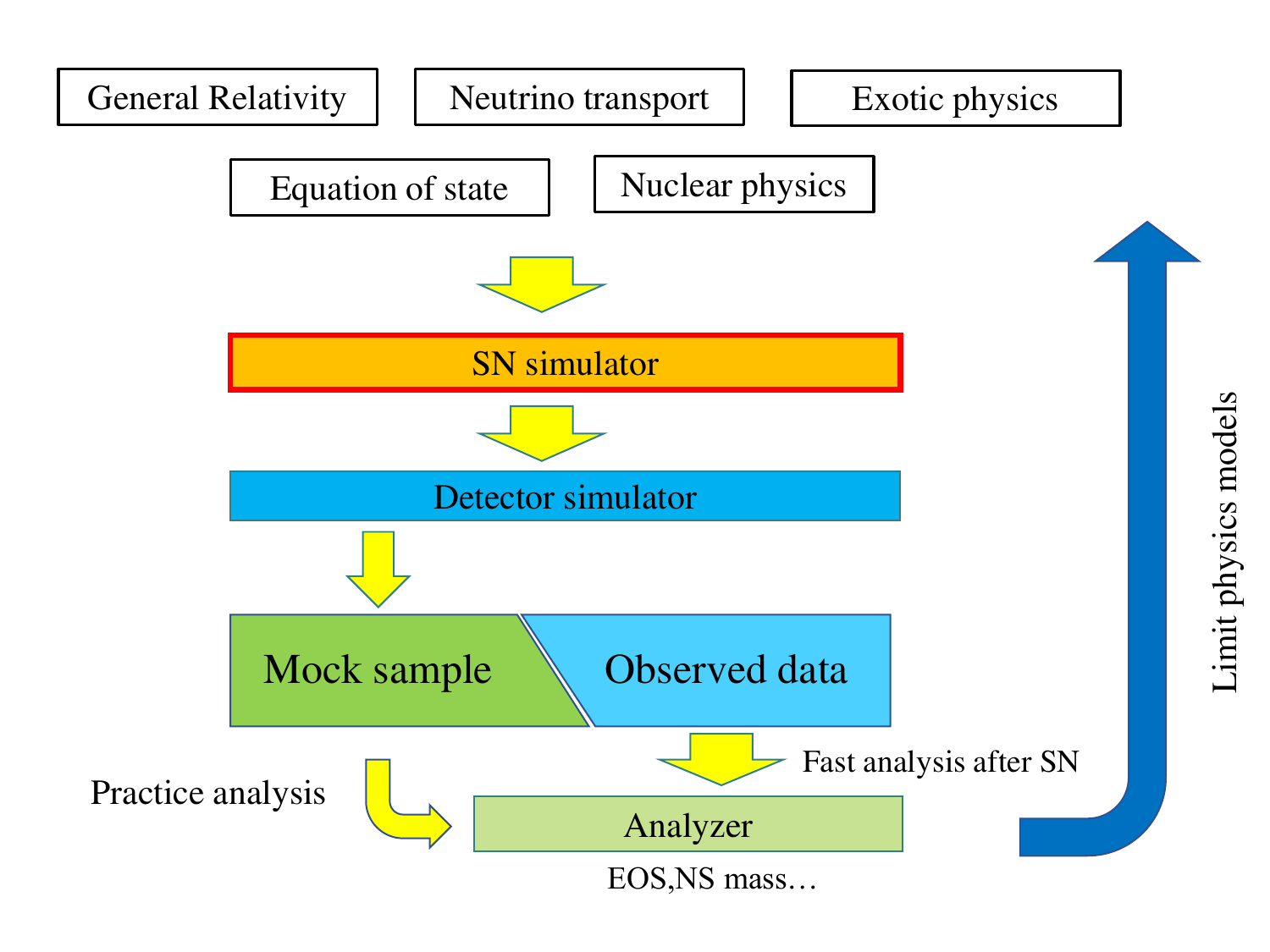}
\caption{Example of a source-to-detector analysis framework linking a supernova simulator, detector simulator, mock or observed burst data, and an event-level analyzer. 
The figure illustrates detector-aware forward modeling in which source physics, detector response, and inference are treated as connected parts of the same analysis chain. 
It is shown here as one concrete implementation rather than as a unique or exclusive pipeline. 
Adapted from \cite{2021PTEP.2021b3E01M}.}
\label{fig:source-to-detector}
\end{figure}

A practical strategy is to use reduced-order emulators, public template databases, and community toolchains. {\tt SNEWPY},\footnote{\url{https://snewpy.readthedocs.io/en/stable/}} {\tt SNOwGLoBES},\footnote{\url{https://github.com/SNOwGLoBES/snowglobes}} {\tt sntools},\footnote{\url{https://github.com/SNEWS2/sntools}} public simulation archives, and analytic/light-curve surrogates represent complementary ways of translating source models into detector observables \cite{2013ApJS..205....2N,2022ApJ...925..107B,2021ascl.soft09019S,2021JOSS....6.2877M,2019MNRAS.489.2227V}. These tools differ in their treatment of source diversity, flavor mapping, detector response, and event generation, but together they make cross-group comparisons and reproducible sensitivity studies possible. An example of this source-to-detector logic is shown in Figure~\ref{fig:source-to-detector}, where simulation outputs, detector response, mock data, and parameter inference are treated as parts of a single forward-modeling loop.

Super-Kamiokande-oriented late-time light-curve studies provide one concrete example of this broader source-to-detector strategy. An early step was an end-to-end framework linking collapse, bounce, PNS cooling, propagation to Earth, and detector response, including a long-time 1D model followed to $20\,\mathrm{s}$ and translated into SK event predictions. Subsequent work replaced purely numerical templates with analytic PNS-cooling light curves, enabling fast parameter estimation from event times and energies. This progression illustrates how detector-level inference benefits from models that are simple enough for likelihood exploration while retaining explicit dependence on physically interpretable PNS quantities \cite{2021PTEP.2021b3E01M,2021PTEP.2021a3E01S}.

\subsubsection{Multi-detector Bayesian inference and degeneracy breaking}
\label{sec:multi-detector-inference}
No single detector can recover the full flavor and spectral content of a CCSN burst. Bayesian joint analysis across detector classes is therefore essential. Water Cherenkov experiments strongly constrain $\bar{\nu}_e$ through inverse beta decay; liquid argon constrains $\nu_e$; scintillator contributes precision spectral information and multiple channels; high-volume Cherenkov counting detectors provide exquisite timing. Combining these channels reduces degeneracies that are irreducible in single-instrument analyses.

An illustrative example is the separation of source evolution and flavor-mapping uncertainties in the first few hundred milliseconds. If only $\bar{\nu}_e$-dominated data are used, changes in accretion luminosity can be partially degenerate with flavor-mapping assumptions. Simultaneous $\nu_e$ information from argon data and elastic-scattering direction constraints from water Cherenkov data can significantly narrow posterior ranges. Similar benefits arise for EOS inference in the cooling phase, where luminosity decline timescales and spectral evolution should be fit jointly across channels.

\begin{figure}[tbp]
\centering
\includegraphics[width=0.45\linewidth]{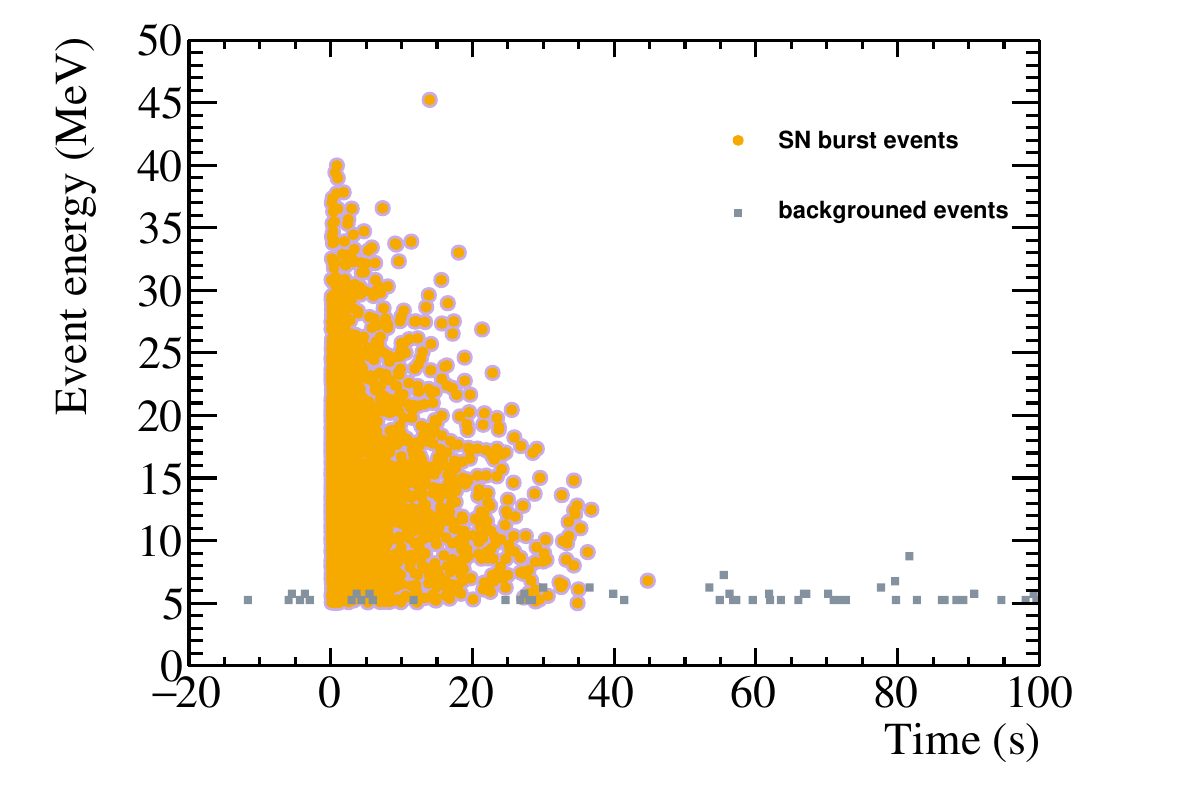}
\includegraphics[width=0.45\linewidth]{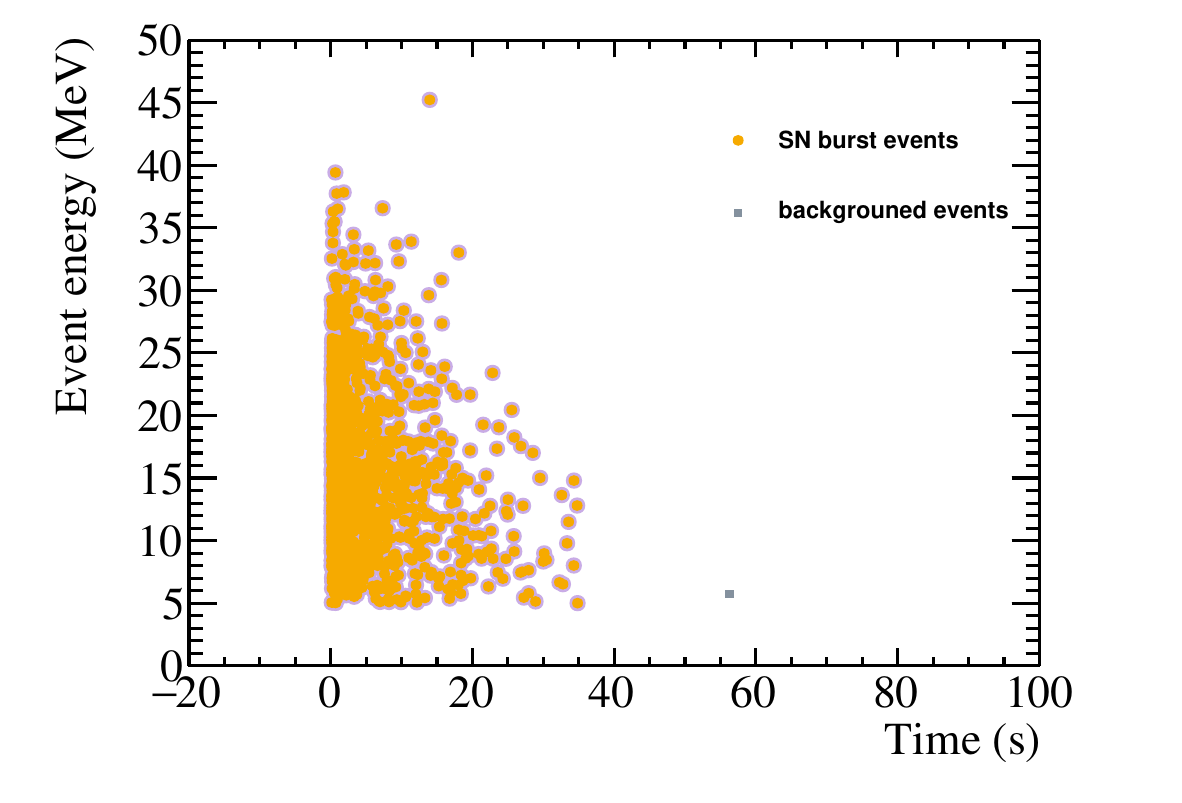}
\caption{Example of background-aware late-time event samples for a Super-Kamiokande-like supernova-neutrino analysis. 
The panels show simulated event energy as a function of time, including both supernova burst events and detector background events. The left panel shows events in the entire SK inner detector (32.5 kt), whereas the right panel shows events after restricting the sample to the fiducial volume (22.5 kt) and applying a spallation cut to suppress muon-induced backgrounds. Both panels use an event-energy threshold of 5 MeV. Such samples illustrate why late-time cooling analyses must include detector backgrounds, event selection, and the identification of the last observed signal candidate as part of the forward model rather than as after-the-fact corrections. 
Adapted from \cite{2025ApJ...992...27N}.}
\label{fig:late-time-background}
\end{figure}

Public and background-aware analysis tools are an important part of this program. {\tt SPECIAL BLEND}\footnote{\url{https://github.com/akira-harada/SPECIAL_BLEND}} implements prompt parameter estimation based on analytic late-time neutrino light curves and demonstrates the practical value of reusable community codes. More recent work extends the same inference framework to realistic SK signal and background samples, with particular attention to identifying the last observed event and using its timing information for model discrimination. These developments show that cooling-tail analyses must treat detector backgrounds and event-selection logic as part of the calculation, not as after-the-fact corrections \cite{2023ApJ...954...52H,2025ApJ...992...27N}. Figure~\ref{fig:late-time-background} illustrates the same idea: once realistic backgrounds are included, the last observed event and the event-selection procedure become part of the inference problem.

To realize this scientifically, collaborations need interoperable likelihood interfaces and shared definitions of timing standards, trigger metadata, detector response, and systematic priors. Community efforts such as the SuperNova Early Warning System (SNEWS) are therefore central to determining ultimate physics reach \cite{2021NJPh...23c1201A,2012ARNPS..62...81S}.

\subsection{Detector channel physics and event reconstruction}
\label{sec:detector-channels}

A future Galactic CCSN will be observed by detectors with markedly different flavor sensitivity, energy response, threshold behavior, and burst-mode systematics. Event reconstruction is therefore not a detector-by-detector post-processing problem, but a forward problem that maps source luminosities and spectra to detector observables through interaction physics, flavor conversion, efficiencies, and calibration uncertainties. The central practical point is complementarity: water Cherenkov detectors anchor the high-statistics $\bar{\nu}_e$ signal, liquid argon is uniquely sensitive to early $\nu_e$ emission, scintillator detectors provide precise spectroscopy and access to multiple channels, and high-volume optical arrays deliver unmatched timing information. A useful discussion of detector physics should therefore combine channel-specific reconstruction issues with a compact framework for comparing expected rates \cite{2007ApJ...669..519I,2022NIMPA102766248A,2018arXiv180504163H,2021EPJC...81..423A,2016JPhG...43c0401A,2011A&A...535A.109A}.

\subsubsection{Compact benchmark rate model}
\label{sec:benchmark-rate-model}

To make detector complementarity quantitative, it is useful to adopt a common late-time benchmark source model and write the interaction rate in channel $a$ as
\begin{equation}
R_a(t)=N_{T,a}\frac{1}{4\pi D^2}\sum_{\alpha\in\mathcal{F}_a}\frac{L_\alpha(t)}{\langle E_\alpha(t)\rangle}\langle \sigma_a\rangle_{\alpha,\mathrm{eff}}(t),
\label{eq:event-rate-benchmark}
\end{equation}
where $N_{T,a}$ is the number of targets, $D$ is the source distance, and $\langle \sigma_a\rangle_{\alpha,\mathrm{eff}}$ denotes the spectrum-averaged cross section including detector thresholds and efficiencies when predicting detected-event rates. These detector-response factors are omitted for the interaction counts in Table~\ref{tab:detector-benchmarks}. Here $\alpha$ labels an incident neutrino or antineutrino species, and $\mathcal{F}_a$ is the set of species contributing to channel $a$. The effective neutrino energy luminosity $L_\alpha(t)$ and mean energy $\langle E_\alpha(t)\rangle$ are calculated from the emitted supernova spectra after applying the adopted flavor mapping, so that $L_\alpha(t)/(4\pi D^2)$ is the energy flux at Earth in species $\alpha$. The sum runs over incident flavors contributing to channel $a$; for single-flavor charged-current channels it has one term, whereas for neutral-current and $\nu$--$e$ scattering channels it runs over all visible active species. In the single-flavor expressions below, $L_\nu$ and $\langle E_\nu\rangle$ denote the same quantities for the selected species.

For clarity, Equations~\eqref{eq:rate-luminosity-meanE}--\eqref{eq:rate-log-derivative} below are not a replacement for full forward modeling; they are fixed-spectral-shape scaling relations intended only for quick sensitivity intuition and detector-comparison bookkeeping.

For a single dominant flavor and a narrow spectrum, Equation~\eqref{eq:event-rate-benchmark} reduces to the familiar approximation
\begin{equation}
R_a(t)\simeq N_{T,a}\,\frac{L_\nu(t)}{4\pi D^2\,\langle E_\nu(t)\rangle}
\,\langle \sigma_a(E_\nu)\rangle_{\mathrm{eff}}.
\label{eq:rate-luminosity-meanE}
\end{equation}
If one further adopts $\sigma_a(E)\simeq k_a E^2$ (a good first-order approximation for inverse beta decay in the supernova energy range), then
\begin{equation}
R_a(t)\propto \frac{L_\nu(t)}{\langle E_\nu(t)\rangle}\,\langle E_\nu^2(t)\rangle
\approx L_\nu(t)\,\langle E_\nu(t)\rangle,
\label{eq:rate-luminosity-scaling}
\end{equation}
where the last step assumes a slowly varying spectral shape parameter. To write the luminosity and mean-energy dependence explicitly, assume
$\sigma_a(E)\propto E^n$ with approximately fixed spectral shape. Then
\begin{equation}
R_a \propto L_\nu\,\langle E_\nu\rangle^{n-1},
\label{eq:rate-powerlaw-scaling}
\end{equation}
and therefore
\begin{equation}
\frac{\delta R_a}{R_a}\simeq \frac{\delta L_\nu}{L_\nu} + (n-1)\frac{\delta \langle E_\nu\rangle}{\langle E_\nu\rangle}.
\label{eq:rate-log-derivative}
\end{equation}
For inverse beta decay ($n\simeq2$), this reduces to
$R_{\mathrm{IBD}}\propto L_{\bar\nu_e}\langle E_{\bar\nu_e}\rangle$. In the late-time equal-spectrum limit, channels with approximately quadratic
energy dependence therefore scale as $R_a\propto \sum_\alpha L_\alpha \langle E_\alpha\rangle$, whereas $\nu$--$e$ scattering scales approximately as $R_a\propto \sum_\alpha L_\alpha$.

To improve reusability of this benchmark, we make the working assumptions explicit: (i) Table~\ref{tab:detector-benchmarks} assumes identical luminosities and spectra for all six neutrino and antineutrino species, so unitary conversion among active flavors applied to these fixed source spectra leaves the incident spectra unchanged; flavor-dependent source models require an explicit mapping as discussed in Section~\ref{sec:flavor-conversion}; (ii) the source model is a common analytic PNS-cooling light curve (references cited above), with channel comparisons performed at fixed distance; (iii) for Table~\ref{tab:detector-benchmarks}, cross sections are averaged over the assumed incident spectra without applying detector efficiencies or analysis energy thresholds, while burst dead-time and saturation effects are neglected; (iv) the table reports interaction counts within the specified target volumes, before further event-selection cuts; and (v) the counts are integrated over $t=1$--$300$~s to compare the modeled PNS-cooling contribution across detectors, rather than to predict full-burst yields. The benchmark rate model is only a bookkeeping approximation; accurate applications should use channel-specific cross sections, angular distributions, quenching, detector smearing, thresholds, and burst-mode systematics \cite{1999PhRvD..60e3003V,2003PhLB..564...42S,2002PhRvD..66c3001B,2021ascl.soft09019S,2021EPJC...81..423A}.

Existing long-time Super-Kamiokande event forecasts also illustrate why benchmark counts should be interpreted together with the adopted source model and integration window: an end-to-end long-time 1D calculation gave an SK yield of order 1800 events at $10\,\mathrm{kpc}$ for its particular model, whereas analytic late-time benchmarks can yield different counts depending on PNS mass, radius, EOS, and the chosen time interval. Such differences are useful diagnostics of model dependence rather than inconsistencies \cite{2021PTEP.2021b3E01M,2019ApJ...881..139S,2021PTEP.2021a3E01S}.

For inverse beta decay, a widely used rough estimate is
$\sigma_{\mathrm{IBD}}\simeq 9.5\times10^{-44}(E_\nu/\mathrm{MeV})^2\,\mathrm{cm}^2$.
Using $L_{\bar\nu_e}=5\times10^{51}\,\mathrm{erg\,s^{-1}}$,
$\langle E_{\bar\nu_e}\rangle=15\,\mathrm{MeV}$, $D=10\,\mathrm{kpc}$, and
$N_p\simeq2\times10^{33}$ (Super-K scale), Equation~\eqref{eq:rate-luminosity-meanE} gives
$R_{\mathrm{IBD}}\sim10^3\,\mathrm{s^{-1}}$ as an order-of-magnitude benchmark.
Using detector mass scaling and channel-dependent cross sections, rough peak-scale rates at
$D=10\,\mathrm{kpc}$ are $\sim(5$--$7)\times10^3\,\mathrm{s^{-1}}$ for Hyper-Kamiokande (Hyper-K; IBD),
$\sim(6$--$10)\times10^2\,\mathrm{s^{-1}}$ for JUNO (IBD), and
$\sim(3$--$6)\times10^2\,\mathrm{s^{-1}}$ for DUNE ($\nu_e+{}^{40}\mathrm{Ar}$ charged current, CC), with
model-dependent variation from luminosity, spectral shape, and flavor conversion \cite{2018arXiv180504163H,2016JPhG...43c0401A,2021EPJC...81..423A,2007ApJ...669..519I}.

Representative benchmark counts are summarized in Table~\ref{tab:detector-benchmarks}. We adopt the two-component analytic fit to model 147S, using the parameters listed in Table~1 of \cite{2021PTEP.2021a3E01S}. The component luminosities are added, and their mean energies are combined using the luminosity-weighted harmonic mean. At each time, a single zero-chemical-potential Fermi--Dirac spectrum is constructed from the combined luminosity and mean energy, with identical emission in all six neutrino and antineutrino species. The analytic template describes PNS cooling and does not include the neutronization burst or accretion-powered emission. The counts in Table~\ref{tab:detector-benchmarks} therefore represent only the modeled cooling contribution integrated over $t=1$--$300$~s, not the full supernova neutrino signal. The target regions are the entire SK inner detector, the fiducial volume of one Hyper-K tank, the full JUNO liquid-scintillator target, and the combined fiducial volume of the four-module DUNE design benchmark. The approximate volumes are converted from the listed masses using densities of $1.00$, $0.856$, and $1.40\,\mathrm{g\,cm^{-3}}$ for water, liquid scintillator, and liquid argon, respectively.

For DUNE, we use tabulated cross sections from SNOwGLoBES \cite{2021ascl.soft09019S}, integrating over incident neutrino energies of $5$--$100$~MeV. Dead time and saturation are neglected. These model-dependent interaction counts are not full-burst detected-event forecasts and scale as $D^{-2}$. For the soft cooling spectra adopted here, low proton recoil energies and scintillation quenching can strongly suppress the observable proton elastic scattering (pES) sample relative to the interaction count in Table~\ref{tab:detector-benchmarks} \cite{2016JPhG...43c0401A}. Water Cherenkov energy thresholds also reduce the observable neutrino--electron scattering sample. Optical-module arrays are not included in this table, because their primary observable is a collective count-rate excess rather than an event-by-event reconstructed sample.

\begin{table}[t]
\caption{Illustrative late-time benchmark interaction counts for a Galactic CCSN at $D=10$~kpc, integrated over $t=1$--$300$~s. Detector efficiencies, analysis energy thresholds, and further event-selection cuts are not applied. ID and FV denote inner detector and fiducial volume, respectively.}
\label{tab:detector-benchmarks}
\centering
\small
\setlength{\tabcolsep}{4pt}
\begin{tabular}{llcll}
\hline
Detector
& \shortstack[l]{Target volume\\
                $(10^3\,\mathrm{m}^3)$}
& \shortstack{Target mass\\
              (kt)}
& Channel
& Benchmark counts \\
\hline
SK
& 32.5 (full ID)
& 32.5
& IBD
& $\sim 1.6\times10^{3}$ \\

& 32.5 (full ID)
& 32.5
& $\nu$--$e$ scattering
& $\sim 2.0\times10^{2}$ \\

Hyper-K
& 187 (FV)
& 187
& IBD
& $\sim 9.5\times10^{3}$ \\

JUNO
& 23.4 (full target)
& 20
& IBD
& $\sim 1.1\times10^{3}$ \\

& 23.4 (full target)
& 20
& pES
& $\sim 1.9\times10^{3}$ \\

DUNE
& 28.6 (FV)
& 40
& $\nu_e + {}^{40}\mathrm{Ar}$ CC
& $\sim 5.9\times10^{2}$ \\

\hline
\end{tabular}
\end{table}

\subsubsection{Water Cherenkov detectors: high statistics and pointing}
\label{sec:water-cherenkov}

Water Cherenkov detectors are expected to collect the largest event samples in a Galactic CCSN, dominated by IBD. They are therefore foundational for high-time-resolution reconstruction of the $\bar{\nu}_e$-dominated light curve. In addition to IBD, elastic scattering on electrons provides a smaller but forward-peaked sample that can constrain the source direction, while interactions on oxygen may contribute secondary information in the higher-energy tail \cite{2007ApJ...669..519I,2022NIMPA102766248A,2018arXiv180504163H}.

A realistic analysis must account for burst-time pileup, dead time, neutron-tagging efficiency, and low-energy reconstruction bias. For nearby events, saturation and data-acquisition behavior during the highest-rate interval may become part of the physics reach itself. These effects are best handled with joint time-energy-angle likelihoods that marginalize over channel fractions and calibration uncertainties, rather than with a single reconstructed light curve.

\subsubsection{Liquid argon detectors: early electron-neutrino sensitivity}
\label{sec:liquid-argon}

Liquid argon time-projection chambers are uniquely sensitive to the $\nu_e$ component through charged-current interactions on argon nuclei. This makes them central to neutronization-burst science and to diagnostics of the earliest post-bounce evolution. Because early-time $\nu_e$ emission is less accessible in most other detector classes, argon data provide disproportionately strong leverage on bounce-time proxies, observable flavor composition, and the onset of the accretion-to-cooling transition \cite{2021EPJC...81..423A}.

To exploit this channel fully, nuclear response modeling and detector reconstruction uncertainties must be propagated through the inference loop. Final-state multiplicities, de-excitation signatures, threshold behavior, and burst-mode electronics response all affect the mapping from incident $\nu_e$ spectra to reconstructed observables. When combined with $\bar{\nu}_e$-dominated water Cherenkov and scintillator data, argon measurements can constrain flavor asymmetries and help separate source evolution from flavor-mapping uncertainties.

\subsubsection{Scintillator detectors: spectroscopy and multi-channel decomposition}
\label{sec:scintillator}

Liquid scintillator detectors combine low thresholds with good energy resolution, making them especially valuable for spectral reconstruction. Although IBD typically dominates the event sample, pES and interactions on carbon provide additional sensitivity to the flavor composition and total energy budget of the burst. When sufficient events remain above detector thresholds, these additional channels can complement IBD measurements of cooling-phase spectral evolution and its dependence on PNS properties and the EOS \cite{2016JPhG...43c0401A,2011PhRvD..83k3006D}.

Because several channels overlap in visible energy, event reconstruction in scintillator detectors should rely on global decomposition rather than simple channel counting. Delayed-coincidence tagging, pulse-shape information, quenching models, and time evolution all contribute to separating components and reducing degeneracies. In this context, we cite diffuse supernova neutrino background (DSNB)-oriented pulse-shape-discrimination work primarily as a detector-method reference whose calibration/classification strategy is transferable to burst analyses, rather than as a direct burst-yield forecast \cite{2024EPJC...84..482C}. Scintillator data therefore provide not only raw statistics but also an important cross-check on spectral evolution inferred from other detector classes.

\subsubsection{High-volume optical modules: collective burst timing}
\label{sec:optical-modules}

Detectors based on large arrays of optical modules in natural media (ice or water) typically detect supernova neutrinos as collective count-rate enhancements rather than individually reconstructed low-energy events. Their strength therefore lies less in flavor discrimination than in exquisite timing sensitivity, which makes them powerful probes of fast luminosity modulations.

These datasets are especially well suited to tests of SASI-like periodicity, turbulence-driven intermittency, and abrupt transitions such as black-hole formation cutoffs \cite{2014ApJ...792...96T,2011A&A...535A.109A}. Because individual event energies are not reconstructed in the same way as in low-energy neutrino detectors, interpretation depends on response kernels integrated over the source spectra. Noise stability, correlated backgrounds, livetime variations, and instrumental nonstationarity therefore become central analysis issues. The physics return of optical arrays is maximized in joint fits with energy-resolving detectors.

\FloatBarrier

\subsection{Scenario-based science return for a future Galactic event}
\label{sec:science-return}

Building on the detector complementarity discussed in Sections~\ref{sec:detector-prospects} and~\ref{sec:detector-channels} and the benchmark counts summarized in Table~\ref{tab:detector-benchmarks}, it is useful to consider representative distance and outcome scenarios for a future Galactic CCSN. The benchmark values should not be interpreted as full-burst forecasts; rather, they provide a compact reference for assessing which detector classes dominate timing, flavor sensitivity, and spectral leverage in different regimes. For an event at $\sim 10\,\mathrm{kpc}$ with successful explosion and canonical neutrino luminosity evolution, current and upcoming detector networks should recover a high-fidelity time profile spanning neutronization through cooling. In this case, one expects robust constraints on bounce-time proxies, accretion-to-cooling transition time, integrated radiated energy, and flavor-dependent spectral evolution. The dominant uncertainty then shifts from counting statistics to model systematics and detector-response priors. For a closer event (few kiloparsecs), subtle features such as periodic modulation and weak spectral-shape changes may become measurable, strongly constraining hydrodynamics and transport. For more distant events, integrated counts and timing coincidence still provide meaningful limits on instability amplitude and remnant evolution.

\begin{figure}[tbp]
\centering
\includegraphics[width=0.70\linewidth]{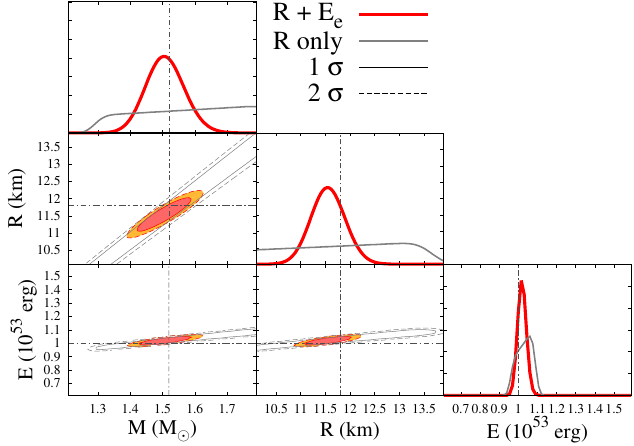}
\caption{Example of protoneutron-star parameter inference from synthetic Super-Kamiokande late-time neutrino data. Comparing fits based on event-rate information alone with fits that also use average-energy information illustrates how joint time-energy information can reduce degeneracies among remnant mass, radius, and total emitted neutrino energy. The inferred precision is template-, distance-, and detector-response dependent. In the legend, $R$ denotes the event rate, whereas on the parameter axes it denotes the PNS radius.
Adapted from \cite{2022ApJ...934...15S}.}
\label{fig:pns-parameter-inference}
\end{figure}

For a Galactic event, late-time light-curve inference can move beyond qualitative classification. Synthetic-data studies using SK-like samples and analytic cooling templates indicate that the remnant neutron-star (NS) mass, radius, and total emitted neutrino energy can be extracted with approximate accuracies of order $0.1\,M_\odot$, $1\,\mathrm{km}$, and $10^{51}\,\mathrm{erg}$ for an event at $8\,\mathrm{kpc}$, under the assumptions of the template model, flavor mapping, and detector response. The same framework can also be inverted to estimate the source distance from neutrinos when external information on the NS radius is available; with a roughly $10\%$ radius prior, distance uncertainties of order $15\%$ at $95\%$ confidence level have been reported. These examples illustrate the broader point that detector-level light curves can constrain both astrophysical and dense-matter parameters, provided degeneracies among distance, remnant structure, EOS, and detector response are propagated \cite{2022ApJ...934...15S,2025ApJ...980..117S}. Figure~\ref{fig:pns-parameter-inference} shows why late-time analyses should use both timing and spectral information: event-rate evolution alone leaves broader degeneracies than a joint time-energy fit.

A failed-explosion or black-hole-forming scenario has especially high diagnostic power. Earlier simulations showed that the duration, luminosity growth, mean-energy increase, and abrupt termination of the neutrino signal depend on progenitor compactness and high-density EOS, while systematic GR studies connected black-hole formation time with progenitor compactness and EOS assumptions \cite{2007ApJ...667..382S,2008PhRvD..78h3014N,2011ApJ...730...70O}. An abrupt luminosity cutoff, if observed across detectors with consistent timing, would tightly constrain remnant collapse time and provide a direct probe of high-density matter and accretion history.
However, progenitor compactness alone does not uniquely determine whether or when the PNS collapses to a black hole. The outcome also depends on the subsequent accretion history, explosion dynamics, and EOS. The practical detectability of such fast transitions is strengthened by combining energy-resolving detectors with high-statistics collective-rate instruments \cite{2011A&A...535A.109A,2018arXiv180504163H,2021EPJC...81..423A,2016JPhG...43c0401A}.
Against this broader background, model-based analyses of the M31-2014-DS1 failed-supernova candidate provide a concrete example of how non-detection can exclude part of a black-hole-formation model space under the assumed source and detector models, constraining progenitor and EOS assumptions for very nearby extragalactic failed-supernova candidates \cite{2025OJAp....8E.167S}. A dedicated Super-Kamiokande search for M31-2014-DS1 subsequently found no significant neutrino excess and placed an upper limit on the electron-antineutrino luminosity, providing an observational complement to the model-based exclusion discussed here \cite{2026ApJ...997L...9N}.

Overall, this scenario view emphasizes that the highest science return comes from joint source-and-detector inference: detector complementarity sets what is measurable, while source-model systematics set what is interpretable. Neutrino data provide the earliest robust timing anchor for a Galactic core-collapse event. Coincident gravitational-wave data, when available, can constrain inner-engine dynamics, while electromagnetic observations constrain the envelope and circumstellar environment.

\section{Summary and Outlook}
\label{sec:summary-outlook}
Supernova neutrino research now stands at a transition point between mature qualitative understanding and emerging quantitative precision. On the theory side, three-dimensional simulations with increasingly realistic microphysics and transport are revealing both robust trends and meaningful diversity across progenitors. On the observational side, a global detector network is poised to record high-statistics, time-resolved neutrino data for the next nearby core collapse.

Three priorities are especially urgent \cite{2021Natur.589...29B,2024RvMP...96b5004V,2024PTEP.2024eB101S}. First, transport fidelity in semitransparent regions must continue to improve, because heating rates, angular distributions, and observable signal predictions are sensitive to closure and resolution choices. Second, source-model ensembles must be expanded and connected consistently to detector-level forward models, so that progenitor, EOS, dimensionality, and remnant-outcome diversity can be propagated into likelihood analyses. Community efforts now span public simulation libraries, {\tt SNEWPY}/{\tt SNOwGLoBES}-style source-to-detector pipelines, event generators, analytic cooling templates, and detector-specific inference tools \cite{2013ApJS..205....2N,2022ApJ...925..107B,2021ascl.soft09019S,2021JOSS....6.2877M}. Late-time light-curve analyses, analytic cooling templates, long-time event forecasts, and background-aware detector likelihoods are part of this broader movement toward reproducible source-to-detector inference \cite{2019ApJ...881..139S,2021PTEP.2021a3E01S,2023ApJ...954...52H,2025ApJ...992...27N}. Third, inference methodologies must treat neutrino flavor conversions, detector calibration, interaction cross sections, and model choices as explicit systematic uncertainties. Both matter-induced conversion and possible collective effects, including fast conversion, can modify the electron-neutrino and electron-antineutrino fluxes and mean energies at Earth, complicating the inference of the total emitted neutrino energy and remnant properties. The quantitative inference prospects discussed here are therefore conditional on the adopted flavor mapping.

If these developments proceed in parallel, a future Galactic event will enable constraints on explosion physics, remnant formation, dense-matter EOS, and neutrino-signal interpretation at an unprecedented level. Supernova neutrinos will then serve not only as a messenger of stellar death, but as an increasingly quantitative probe of matter and dynamics under extreme conditions, provided theory and detector systematics are propagated alongside statistical errors.

\bibliographystyle{unsrt}

\end{document}